\documentclass[aps,pra,twocolumn,superscriptaddress]{revtex4-1}
\usepackage{graphicx,subfigure}
\usepackage{amsmath,amssymb,bbold}
\usepackage{xcolor}
\usepackage{natbib,hyperref}
\usepackage{placeins}
\hypersetup{colorlinks=true,allcolors=blue!60!black}

\begin{document}

\title{Improving sensitivity in $4$-pulse DEER spectroscopy with broadband observer pulses}
\author{Eric R. Lowe}
\email{elowe2@umbc.edu}
\affiliation{Department of Physics, University of Maryland Baltimore County, Baltimore, MD 21250, USA}
\author{Stefan Stoll}
\email{stst@uw.edu}
\affiliation{Department of Chemistry, University of Washington, Seattle, WA 98195, USA}
\author{J.~P.~Kestner}
\email{jkestner@umbc.edu}
\affiliation{Department of Physics, University of Maryland Baltimore County, Baltimore, MD 21250, USA}
\email[]{stst@uw.edu, jkestner@umbc.edu}
\begin{abstract}
Increasing the observer excitation bandwidth in double electron--electron resonance (DEER) spectroscopy increases the absolute modulation-to-noise ratio. We show that this bandwidth increase can be achieved using swept observer pulses, with the observer spins inverted by a composite pulse to avoid phase dispersion, an approach we call BERTS (broadband echo refocused by triple sweep) DEER. To compare this with conventional DEER using monochromatic Gaussian observer pulses, we numerically optimize the pulse shapes of both sequences for nitroxide and copper spin labels, accounting for the microwave resonator transfer function and a power constraint. While the benefit for nitroxides is modest, for copper, swept observer pulses increase the modulation-to-noise ratio by 45\% compared to Gaussian observer pulses.
\end{abstract}

\maketitle

\section{Introduction}\label{sec:intro}

\begin{figure}
\centering
\includegraphics{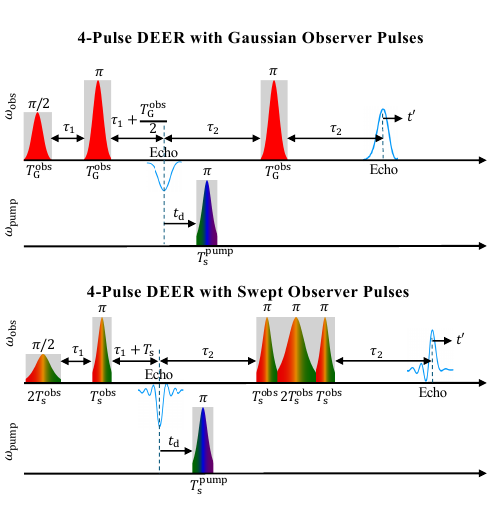}
\caption{Top: A four-pulse DEER sequence composed of Gaussian monochromatic observer pulses and a swept pump pulse. Bottom: A four-pulse DEER sequence where the first two observer pulses are swept following a KBB scheme and the third observer pulse is a $1:2:1$ composite swept pulse.}
  \label{fig:1}
\end{figure}

Double electron--electron resonance (DEER) in combination with site-directed spin labeling is a versatile electron paramagnetic resonance (EPR) technique for studying protein conformational ensembles \cite{milov1984electron,milov1998pulsed,jeschke2000dipolar,schiemann2007spin,bode2008peldor,jeschke2012deer}. In four-pulse DEER, shown in the top panel of Fig.~\ref{fig:1}, the amplitude of the refocused echo generated by the three observer pulses is modulated by the timing of the pump pulse. The modulation frequency reveals the magnetic dipolar coupling between the pump and observer spins, and thereby their inter-spin distance. DEER is typically only practical for inter-spin distances less than 8 nm \cite{Schiemann_Prisner_2007} due to the rapid decrease of the dipolar coupling frequency with distance and the associated long acquisition times. In this work, we propose a method to increase DEER sensitivity by increasing the modulation-to-noise ratio ($\mathit{MNR}$) of the signal through shaped observer pulses, enabling the measurement of longer distances and higher sample throughput.

In EPR, high-speed arbitrary waveform generators (AWGs) with sub-nanosecond resolution can be used to synthesize amplitude- and phase-modulated pulses that cover frequency bands much wider than those achievable with traditional monochromatic square pulses. These approaches include adiabatic, chirped, composite, and optimal-control pulses, all aimed at broadband excitation \cite{silver_highly_1984,fu_evaluation_1996,park_spin-echo_2009,spindler_shaped_2012,lowe2024optimizing}. The use of shaped pulses to increase excitation bandwidth is an active field of research\cite{,doll_fourier-transform_2014,teucher2018improved,bahrenberg2019rdeer,scherer2020optimising,endeward_implementation_2023,panariti2024control,lenjer2025electron}. 

Currently, DEER spectroscopy with shaped pulses employs amplitude-modulated monochromatic observer pulses paired with an amplitude- and phase-modulated pump pulse. Commonly, this involves Gaussian-shaped observer pulses and some type of frequency-swept pump pulse, such as a hyperbolic secant \cite{teucher2018improved}, as depicted in the top panel of Fig.~\ref{fig:1}. Using frequency-swept observer pulses is challenging because simple frequency sweeps lead to a quadratic phase dispersion across the swept bandwidth at the time of the echo.

In this paper, we show that a composite swept third observer pulse allows the bandwidth of the observer sequence to be significantly enhanced without degrading the phase-coherent echo. We call this approach BERTS (broadband echo refocused by triple sweep) DEER. Using both a simple heuristic and quantitative spin dynamics simulations, we simulate DEER performance with our new sequence that uses swept pulses for both observer and pump pulses and compare it to a standard pulse sequence that uses monochromatic Gaussian observer pulses and a swept pump pulse. In the pulse design, we account for an excitation power constraint and the bandwidth limitation effects of the resonator. We find that the improvements for nitroxide--nitroxide DEER are modest, but for copper--copper DEER, using swept observer pulses can significantly improve the DEER signal modulation.

Our proposed frequency-swept observer sequence is depicted in the bottom panel of Fig.~\ref{fig:1}. To obtain the first echo, we use a Kunz--B\"{o}hlen--Bodenhausen (KBB) sequence \cite{kunz_use_1986,kunz_frequency-modulated_1987,bohlen_refocusing_1989} with the swept $\pi/2$ and $\pi$ pulse of durations $2T_\mathrm{s}^\text{obs}$ and $T_\mathrm{s}^\text{obs}$, respectively. This produces a phase-dispersion-free echo. To refocus the echo, a second $\pi$ pulse is used. However, a single swept $\pi$ pulse is inadequate, as it will introduce phase dispersion. For example, a single $100$ ns hyperbolic secant $\pi$-pulse swept across a $100$ MHz bandwidth will have a roughly quadratic phase dispersion, $\Delta \phi \propto 0.07^\circ/\mathrm{MHz}^2\times\delta\omega^2$, where $\delta\omega$ is the frequency offset. This corresponds to a phase dispersion of about $170^\circ$ at the edges of the bandwidth. To eliminate this dispersion, we use a composite pulse consisting of three consecutive swept $\pi$ pulses with duration ratio 1:2:1, as first introduced by Hwang et al.~\cite{hwang1997broadband}. Other composite swept pulses with different durations and sweep directions can accomplish the same goal \cite{sarkar2021chirp}. Although these durations need not be related to the durations of the initial $\pi$ pulse, in practice it is desirable for the initial $\pi$ pulse and the first and last $\pi$ pulses of the composite pulse to all have the minimal duration possible given the available power. The main benefits of using swept observer pulses compared to monochromatic pulses are the increased bandwidth and the sharper edges of their excitation profiles, increasing the number of excited spins.

\section{Performance Estimate}\label{sec:idealized}

To improve the sensitivity of DEER, we seek to maximize the absolute modulation-to-noise ratio, $\mathit{MNR}$ \cite{scherer2020optimising,karas2026towards}, which can be written as the product of the fractional modulation depth, $\lambda$, and the overall signal-to-noise ratio, $\mathit{SNR}$,
\begin{equation}\label{eq:MNR}
    \mathit{MNR} = \lambda \times \mathit{SNR}
    = \lambda \times \frac{S}{N}.
\end{equation}
We calculate the integrated signal, $S$, using a boxcar integration of the transient signal $V_\mathrm{sig}(t')$ about the echo maximum,
\begin{equation}\label{eq:signal}
    S=\int_{-T_\mathrm{box}/2} ^{T_\mathrm{box}/2} V_\mathrm{sig}(t') \text{d}t',
\end{equation}
where $T_\mathrm{box}$ is the integration window width. The integrated noise, $N$, is calculated as the root mean square fluctuation during $T_\mathrm{box}$,
\begin{equation}\label{eq:noise}
    N = \sqrt{\int_{-T_\mathrm{box}/2}^{T_\mathrm{box}/2} \int_{-T_\mathrm{box}/2}^{T_\mathrm{box}/2} \langle n(t)n(t')\rangle \mathrm{d}t\mathrm{d}t'},
\end{equation}
where $n(t)$ is the noise process. Assuming white noise, the autocorrelation becomes a delta function,
\begin{equation}\label{eq:noise_white}
    N = \sqrt{\int_{-T_\mathrm{box}/2}^{T_\mathrm{box}/2} \int_{-T_\mathrm{box}/2}^{T_\mathrm{box}/2} n_0^2 \delta(t-t') \mathrm{d}t\mathrm{d}t'}=\sqrt{{n_0^2}T{_\mathrm{box}}},
\end{equation}
where $n_0^2$ is the noise power spectral density. This gives us the dimensionless quantity, 
\begin{equation}\label{eq:SNR}
    \mathit{SNR} = \frac{1}{\sqrt{n_0^2 T_\mathrm{box}}}\int_{-T_\mathrm{box}/2} ^{T_\mathrm{box}/2} V_\mathrm{sig}(t') \text{d}t'.
\end{equation}

In the following, we first give a computationally efficient estimate of the improvement one might expect from replacing Gaussian observer pulses with swept pulses for exemplary nitroxide and copper spin labels for varying power constraints and resonator bandwidths. The estimate is built on approximating the excitation profiles by idealized analytical profiles. After that, we
carry out accurate but computationally more demanding numerical optimizations using explicit quantum spin dynamics.

\subsection{Excitation Profiles}

We consider an idealized scenario where we are able to construct pulses with no limit on pulse length and no distortions from the experimental setup such as nonlinear amplifiers. We will use a power constraint, $\omega_1 \leq \omega_\mathrm{max}$, to account for the fact that spectrometers have limited excitation power. For Gaussian pulses, we approximate the total excitation profile, i.e., the probability of a spin packet of frequency $\omega$ to be in the transverse plane of the Bloch sphere at the end of the observer sequence, as
\begin{equation}\label{eq:Gaussian_excitation}
    X_\mathrm{G}(\omega; \omega_\mathrm{center}, \mathit{BW}_\mathrm{G})=\exp \left(- \frac{(\omega-\omega_\mathrm{center})^2}{\mathit{BW}_\mathrm{G}^2} \right),
\end{equation}
where $\omega_\mathrm{center}$ is the carrier frequency of the pulses and $\mathit{BW}_\mathrm{G}$ is the excitation bandwidth, and $X_\mathrm{G}(\omega)$ is called the excitation profile. 
 
\begin{figure}
  \centering
  \includegraphics{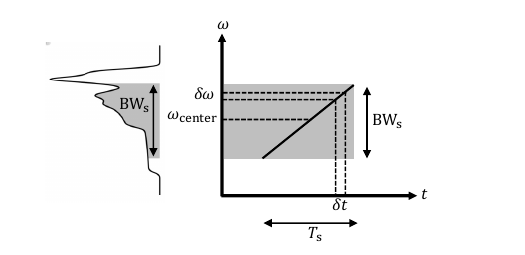}
  \caption{Cartoon image of a linear swept pulse frequency over time $T_\mathrm{s}$ and bandwidth $\mathit{BW}_\mathrm{s}$, resulting in excitation over the corresponding region of the sample spectrum.}
  \label{fig:2}
\end{figure}

We consider swept pulses to produce perfectly rectangular excitation profiles. Thus, the total excitation profile of the swept observer sequence is
\begin{equation}\label{eq:swept_excitation}
    X_\mathrm{s}(\omega; \omega_\mathrm{center}, \mathit{BW}_\mathrm{s})= 
    \begin{cases}
			1 & |\omega-\omega_\mathrm{center}| \leq \mathit{BW}_\mathrm{s}/2\\
            0 & \text{otherwise}
		 \end{cases},
\end{equation}
as sketched in Fig.~\ref{fig:2}. The pump excitation profile, i.e., the probability a spin packet is inverted by the pump pulse, is also given by Eq.~\eqref{eq:swept_excitation}.

The maximum values of $\mathit{BW}_\mathrm{G}$ and $\mathit{BW}_\mathrm{s}$ are constrained by the available maximum power, $\omega_1$. For a rectangular $\pi$ pulse of duration $t_\mathrm{pulse}$, one must have $\omega_\mathrm{max}t_\mathrm{pulse}\geq\pi$ in order to fully rotate the spin packet at $\omega_\mathrm{center}$. This corresponds to the bandwidth constraint,
\begin{equation} \label{eq:BWG_constraint}
    \mathit{BW}_\mathrm{G} \leq \omega_\mathrm{max}/\pi.
\end{equation}
This disregards the effect of the resonator profile on the Gaussian pulses, but since the center frequency of these pulses will be aligned with the resonator, that effect will not be important.

For swept pulses, consider an idealized linear sweep at constant maximum amplitude $\omega_\mathrm{max}$ over a bandwidth $\mathit{BW}_\mathrm{s}$ with sweep rate $\mathit{BW}_\mathrm{s}/T_\mathrm{s}$, as shown in Fig.~\ref{fig:2}. For a given spin packet at Larmor frequency $\omega_0$, the non-interacting Hamiltonian in the rotating frame of the driving frequency is
\begin{equation}
    \hat{H}_\mathrm{drive}(\omega_0,t)=\left(\omega_0-\dot{\phi}(t)\right)\hat{S}_z+\omega_\mathrm{max}\hat{S}_x,
\end{equation}
where the $\hat{S}_{i}$ are the usual spin-1/2 operators, and $\dot{\phi}(t)=\omega_\text{center}-BW_\mathrm{s} \left(1/2 + t/T_\mathrm{s}\right)$. The spin packet is effectively rotated only while the pulse is nearly resonant, $\omega_0-\dot{\phi}(t) \ll \omega_\text{max}$. Denote the frequency segment for which this condition is satisfied as $\delta \omega$ and the corresponding time interval as $\delta t = T_\mathrm{s} \delta \omega/BW_\mathrm{s}$. At the edges of that interval, the near-resonant condition becomes $BW_\mathrm{s} \delta t/(2T_\mathrm{s}) \ll \omega_\text{max}$. Meanwhile, to carry out, e.g., a $\pi$ pulse, one must have $\omega_\text{max}\delta t = \pi$. Combining these two conditions gives the swept bandwidth constraint, $BW_\mathrm{s} \ll 2 \omega_\text{max}^2 T_\mathrm{s}/\pi$. To make this more concrete, we proceed with $BW_\mathrm{s} \leq \omega_\text{max}^2 T_\mathrm{s}/10$, where we have arbitrarily chosen a factor of $\pi/20$ as sufficient to satisfy the near-resonant condition. (We will see later that the exact value of the numerical factor is unimportant.) This analysis has omitted the fact that the resonator transfer function, $H_\text{res}(\omega)$, introduces a frequency dependence of the driving amplitude that acts on the spin, but it is straightforward to include this effect by averaging the amplitude over the sweep bandwidth, resulting in the final constraint
\begin{equation}\label{eq:BW_constraint}
    \mathit{BW}_\mathrm{s} \leq \frac{\omega_\mathrm{max}^2 T_\mathrm{s}}{10\cdot \mathit{BW}_\mathrm{s}} \int_{\omega_\mathrm{center}-\mathit{BW}_\mathrm{s}/2}^{\omega_\mathrm{center}+\mathit{BW}_\mathrm{s}/2}|H_\mathrm{res}(\omega)|^2\text{d}\omega.
\end{equation}
While this condition generally cannot be analytically evaluated, it can easily be solved numerically to find the maximum bandwidth for any given resonator function.

In the remainder of the paper we will assume
\begin{equation}\label{eq:resonator_function}
H_{\text{res}}(\omega)
=\frac{1}{
1+\text{i}Q_\mathrm{L}
\left(\frac{\omega}{\omega_{\text{res}}}
-
\frac{\omega_{\text{res}}}{\omega}\right)
},
\end{equation}
where $Q_\mathrm{L}$ is the loaded quality factor of the resonator and $\omega_\mathrm{res}$ is the resonator frequency, for which we will be using $\omega_\mathrm{res}/2\pi=33$ GHz for all simulations. This assumes the resonator is critically coupled, but a similar analysis can be done for under- or over-coupled resonators.

\subsection{$\mathit{MNR}$ Calculation}

The DEER signal modulation depth, $\lambda$, is given by the fraction of spins
excited by the swept pump pulse but not by the observer pulse sequence,
\begin{equation} \label{eq:mod_depth}
    \lambda = \int P(\omega)\, X^\text{pump}(\omega)\, \bigl(1 - X^\text{obs}(\omega)\bigr)\, \mathrm{d}\omega,
\end{equation}
where $P(\omega)$ is the spectral density of the sample, normalized so that
$\int P(\omega)\,\mathrm{d}\omega = 1$. The excitation profiles $X^\text{pump}(\omega)$
and $X^\text{obs}(\omega)$ give the probability that a spin at frequency $\omega$
is fully excited by the pump pulse and by the observer sequence, respectively.
The pump profile is $X_\mathrm{s}(\omega)$, parameterized by $\omega_\mathrm{center}^\text{pump}$
and $\mathit{BW}^\text{pump}$, and the observer profile, $X_\mathrm{G}(\omega)$ or $X_\mathrm{s}(\omega)$ depending on the observer pulses, is parameterized by
$\omega_\mathrm{center}^\text{obs}$ and $\mathit{BW}^\text{obs}$.
Because $P(\omega)$ is a spectral density and $X(\omega)$ is a probability, we refer
to their product, $P(\omega)X(\omega)$, the expected spectral density of fully
excited spins, as the ``excitation density.''

The echo amplitude, $V_\mathrm{peak}$, is given by the integrated excitation density
of spins excited by the observer sequence but not by the pump pulse, filtered back
through the resonator,
\begin{equation} \label{eq:signal_peak}
    V_\mathrm{peak} = V_0 \int P(\omega)\, X^\text{obs}_\mathrm{filt}(\omega)\, \mathrm{d}\omega,
\end{equation}
where
\begin{equation}
    X^\text{obs}_\mathrm{filt}(\omega) \equiv |H_\mathrm{res}(\omega)|\, X^\text{obs}(\omega)\, \bigl(1 - X^\text{pump}(\omega)\bigr).
\end{equation}

The time-domain echo signal is approximated as a Gaussian,
\begin{equation}\label{eq:swept_echo_signal}
    V_\mathrm{sig}(t)=V_\mathrm{peak}\exp \left( -\frac{t^2}{2\varGamma^2} \right),
\end{equation}
where the echo width $\varGamma$ is given by the inverse of the frequency-domain standard deviation of the excitation density,
\begin{multline}
\label{eq:standard_deviation}
    \varGamma = \left(\frac{1}{V_\mathrm{peak}}\int (\omega-\mu)^2    P(\omega)  X^\text{obs}_\mathrm{filt}\left(\omega\right) \text{d}\omega \right)^{-1/2}
\end{multline}
where $\mu$ is the mean
\begin{equation}\label{eq:mean}
    \mu =\frac{1}{V_\mathrm{peak}} \int \omega   X^\text{obs}_\mathrm{filt}(\omega) P(\omega) \text{d}\omega.
\end{equation}

Substituting Eq.~\eqref{eq:swept_echo_signal} into Eqs.~\eqref{eq:MNR}-\eqref{eq:SNR} gives the final expression
\begin{equation}\label{eq:swept_MNR}
    \mathit{MNR}=\lambda V_\mathrm{peak} \frac{\sqrt{2\pi} \varGamma  }{\sqrt{n_0^2 T_\mathrm{box}}} \text{erf}\left(\frac{T_\mathrm{box}}{2\sqrt{2}\varGamma}\right).
\end{equation}

For a Gaussian echo, the optimal boxcar integration window is approximately $T_\mathrm{box}=2.8\varGamma$ \cite{davies1993electronics}, which is the value we will use in all subsequent echo integrations. The Fourier transform of the boxcar window is a sinc function with width $\propto 1/T_\mathrm{box} \propto 1/\varGamma$, so the low-pass filter induced by the integration window is always matched to the echo width.

The $\mathit{MNR}$ in Eq.~(\ref{eq:swept_MNR}) depends on the resonator transfer function through $V_\mathrm{peak}$ and $\varGamma$, the type of observer pulse (Gaussian or swept, which we continue to indicate via a subscript, $\mathit{MNR}_\mathrm{G/s}$), the external magnetic field $B_0$ that shifts the spectrum relative to the resonator frequency, and the pulse parameters, $\mathit{MNR} = \mathit{MNR}_\mathrm{G/s}(Q_\mathrm{L},\omega_\mathrm{res}, B_0, \omega_\mathrm{center}^\text{obs},\mathit{BW}_{G/s}^\text{obs},\omega_\mathrm{center}^\text{pump},\mathit{BW}_\mathrm{s}^\text{pump})$.

\subsection{Results}
To compare the best swept observer sequence to the best Gaussian observer sequence, we separately maximize $\mathit{MNR}_\mathrm{G}$ and $\mathit{MNR}_\mathrm{s}$ over the parameters $\{\omega_\mathrm{center}^\text{obs},\mathit{BW}_{G/s}^\text{obs},\omega_\mathrm{center}^\text{pump},\mathit{BW}_\mathrm{s}^\text{pump}\}$, for a given spectrum $P(\omega)$, resonator quality $Q_\mathrm{L}$, and maximum driving strength $\omega_\mathrm{max}$, subject to the bandwidth constraints of Eqs.~\eqref{eq:BWG_constraint} and \eqref{eq:BW_constraint} with $T_\mathrm{max}=300$ ns, as dipolar evolution can occur during longer swept pulses \cite{endeward_implementation_2023}.

\begin{figure}
  \centering
  \includegraphics{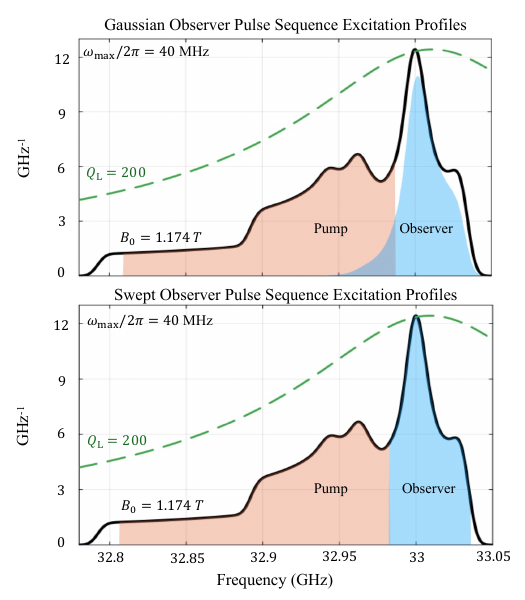}
  \caption{Q-band nitroxide spectrum (black) with optimized pump and observer excited-spin densities for monochromatic Gaussian (top) and swept (bottom) observer pulses. The green dashed line indicates $|H_\mathrm{res}|$.}
  \label{fig:3}
\end{figure}
\begin{figure}
  \centering
    \includegraphics{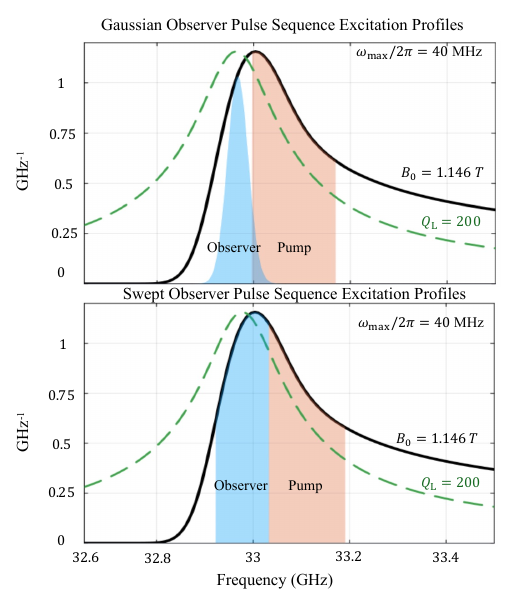}
  \caption{Q-band copper(II) spectrum (black) with optimized pump and observer excited-spin densities for monochromatic Gaussian (top) and swept (bottom) observer pulses. The green dashed line indicates $|H_\mathrm{res}|$.}
  \label{fig:4}
\end{figure}

\begin{figure}
  \centering
  \includegraphics{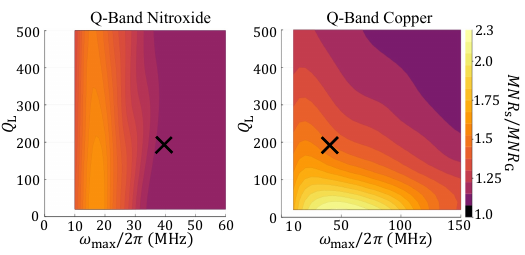}
  \caption{Estimated improvement ratio $\mathit{MNR}_\mathrm{s}/\mathit{MNR}_\mathrm{G}$ for the exemplary nitroxide (left) and copper (right) spectra. The black crosses indicate $\omega_\mathrm{max}/2\pi=40$ MHz and $Q_\mathrm{L}=200$, the values used in the quantitative modeling in Section \ref{sec:realistic}.}
  \label{fig:5}
\end{figure}

We consider the Q-band spectra of a nitroxide radical and a copper(II) complex. Their spin Hamiltonian parameters are listed in Table~\ref{tab:spin_params}, and the spectral densities are plotted in Figs.~\ref{fig:3} and \ref{fig:4}.
\begin{table}[b]
\begin{tabular}{|c|c|c|} 
\hline
~ & Nitroxide & Copper \\
\hline
Quantity & Value & Value \\
\hline
$g_{xx}$ & $2.0093$ & $2.057$\\
$g_{yy}$ & $2.0065$ & $2.057$\\
$g_{zz}$ & $2.0022$ & $2.277$\\
\hline
$A_{xx}$ (MHz) & $16$ & $28$ \\
$A_{yy}$ (MHz) & $20$ & $28$ \\
$A_{zz}$ (MHz) & $100$ & $454$ \\
\hline
$\Delta \nu$ (MHz) & $5$ & $100$ \\
\hline
\end{tabular}

\caption{\label{tab:spin_params} Parameters of the example nitroxide and copper spectra used, where $\Delta \nu$ is the linewidth. The values are canonical for MTSSL \cite{griffith1974shape,engstrom2001ab,brustolon1990proton,keith1977factors,burks2010effect}
and dHis-Cu(II) \cite{singewald2023measurement,hasanbasri2023efficient,kowalski2011spin} spin labels respectively.}
\end{table}
For the nitroxide spectrum, we optimized $\mathit{MNR}$ values for a range of $10$ MHz $\leq \omega_\mathrm{max}/2\pi\leq 60$ MHz and $20\leq Q_\mathrm{L}\leq 500$. Since its spectral bandwidth is $240$ MHz, larger values of $\omega_\mathrm{max}$ do not affect $\mathit{MNR}$ values as the spectrum can be fully excited with the given power. The copper spectrum is much broader, about $5$ GHz in total, so we optimized $\mathit{MNR}$ values for a range of $10$ MHz $\leq \omega_\mathrm{max}/2\pi\leq 150$ MHz and $20\leq Q_\mathrm{L}\leq 500$. Typically, multiple experiments are needed across the broad copper spectrum to average out any orientation selectivity effects \cite{casto2023store,hasanbasri2024orientational}, but for now we ignore this. Later, in Sec.~\ref{sec:realistic}, we will optimize for different portions of the copper spectrum. Figure~\ref{fig:5} shows the ratio of the optimal values of $\mathit{MNR}_\mathrm{s}/\mathit{MNR}_\mathrm{G}$ over these ranges of $Q_\mathrm{L}$ and $\omega_\mathrm{max}$. In an experimentally reasonable scenario, $\omega_\mathrm{max}/2\pi=40$ MHz and $Q_\mathrm{L}=200$, the improvement ratio is $13\%$ for the nitroxide and $45\%$ for the copper spectrum. The resulting optimized excitation profiles for each spectrum are shown in Figs.~\ref{fig:3} and \ref{fig:4}.

For the nitroxide spectrum, the resonator bandwidth is not a limiting factor, and as long as the maximum driving amplitude is above about 35 MHz, the Gaussian pulses have enough bandwidth that swept pulses only provide a small improvement that is due to the sharper edges of the excitation profile. This is shown in Fig.~\ref{fig:3}, where we plot the excited-spin density, $X(\omega)P(\omega)$, along with the spectrum, $P(\omega)$, and $|H_\mathrm{res}|$ (the latter being renormalized for display on the same scale as the excited-spin density). Here, we see that $40$ MHz is enough power to essentially cover the entire spectrum between observer and pump pulses and so the only benefit of swept observer pulses comes from the sharper edges of the excitation profile, leading to an $\mathit{MNR}$ improvement of $13\%$. 

For the much broader copper spectrum, the Gaussian bandwidth limitation \eqref{eq:BWG_constraint} is severe. By contrast, the bandwidth of a swept pulse can be increased by lengthening the sweep time \eqref{eq:BW_constraint}, yielding an MNR improvement of up to $200\%$. For the swept pulses, performance is ultimately limited by the resonator bandwidth, since regardless of how broadband the excitation is, the echo signal is filtered by the resonator transfer function for detection. Figure~\ref{fig:4} shows that the swept observer pulses produce an excitation profile with both sharper edges and a substantially broader excitation bandwidth than Gaussian observer pulses. For $\omega_\mathrm{max}/2\pi=40$ MHz and $Q_\mathrm{L}=200$, this gives an $\mathit{MNR}$ improvement of $45\%$.

Since Fig.~\ref{fig:5} essentially stems from the bandwidth constraints of Eqs.~\eqref{eq:BWG_constraint} and \eqref{eq:BW_constraint}, we have checked that the results are generally insensitive to the somewhat arbitrary choice of the numerical factor used to convert a $\ll$ statement into the $\leq$ of Eq.~\eqref{eq:BW_constraint}. Doubling or halving this factor only changes $\mathit{MNR}_\mathrm{s}/\mathit{MNR}_\mathrm{G}$ by at most $10\%$ across the entire sampled space. This insensitivity is partly because both the Gaussian and the swept observer sequences use a swept pump pulse, so $\lambda$ will be similarly affected for both. Another reason is that the signal from the swept observer sequence does not need to saturate the limit since the resonator bandwidth is what limits $\mathit{MNR}$ except in regions of very low power ($\omega_\mathrm{max}/2\pi<20$ MHz) or wide resonator bandwidth ($Q_\mathrm{L}<50$). $\mathit{MNR}$ is also relatively insensitive to the numerical factor of $\omega_\mathrm{max}/\pi$ that bounds the bandwidth of the Gaussian pulses used in Eq.~\eqref{eq:BWG_constraint}. Doubling or halving this factor only changes $\mathit{MNR}_\mathrm{s}/\mathit{MNR}_\mathrm{G}$ by at most a factor of $20\%$ across the entire sampled space. This is because doubling the observer excitation bandwidth doubles the signal but not the $\mathit{SNR}$, as the wider bandwidth also admits more noise during echo detection. Increasing the observer bandwidth also requires placing the pump pulse farther from the resonator center, where it excites fewer spins.

An interesting observation that emerges from the optimization is that the optimal fractions of the spectrum that the observer and pump pulses excite is not $50\%$ for each, even when disregarding the effect of the resonator. In Fig.~\ref{fig:3}, we see that the optimal excitation bandwidth when using swept observer pulses is lower than $50\%$ of the total spectrum despite having enough power to excite more spins. In fact, setting aside any distortions from the resonator transfer function, the optimal $\mathit{MNR}$ occurs when the observer sequence excites $1/3$ of the spins and the pump pulse inverts the remaining $2/3$, regardless of the details of the spectral lineshapes. To explain this, let $x$ be the fraction of the spins excited by the observer sequence, and $1-x$ be the fraction excited by the pump pulse. Then the modulation depth is $\lambda = 1-x$ and the echo amplitude is $V_\mathrm{peak} \propto x$. The echo duration is the inverse of the bandwidth of excited observer spins, $t_\mathrm{echo} \propto 1/x$. The product of the echo amplitude and echo width, a proxy for the integrated echo, is then independent of $x$. Meanwhile, the noise is $\propto \sqrt{t_\mathrm{echo}}$, so $\mathit{SNR} \propto \sqrt{x}$. Thus, $\mathit{MNR} = \lambda \mathit{SNR} \propto (1-x) \sqrt{x}$, which is maximal at $x=1/3$.

\section{Quantitative Model}\label{sec:realistic}

With the general intuition now established by the heuristic treatment of the previous section, we turn to a more quantitative spin-physics simulation and optimization, using the same nitroxide and copper labels. Since the simulation is computationally demanding, we will only consider one scenario, the one marked on Fig.~\ref{fig:5}, $\omega_\mathrm{max}/2\pi=40$ MHz and $Q_\mathrm{L}=200$.

\subsection{Model}\label{sec:model}

We consider an ensemble of spin pairs in a static external magnetic field of magnitude $B_0$ pointed along the $z$-axis. The two spins in a given pair, referred to as spin A and spin B, have resonant frequencies $\omega_{\text{A}}$ and $\omega_{\text{B}}$ drawn from the spectral distribution at that field strength, $P(\omega;B_0)$. A perpendicular, oscillatory magnetic field allows control of the spins. For an inter-spin distance of $2$-$10$ nm, their interaction is dominated by the dipolar coupling. In a reference frame rotating at a carrier frequency, $\omega_\mathrm{c}$, typically chosen to be at the center of the spectrum, and ignoring all non-secular terms, we have the Hamiltonian

\begin{multline}\label{eq:Hamiltonian}
\hat{H}(t) = (\omega_\mathrm{A} - \omega_\mathrm{c})\hat{S}_z^\text{A}  + (\omega_\mathrm{B} - \omega_\mathrm{c})\hat{S}_z^\text{B}  
\\
+ \omega_{1x}(t)(\hat{S}_x^\text{A} +\hat{S}_x^\text{B} )  
+ \omega_{1y}(t)(\hat{S}_y^\text{A} +\hat{S}_y^\text{B} ) 
\\
+ \omega_{\perp}(1-3\cos^2 \theta)\hat{S}_z^\text{A} \hat{S}_z^\text{B} ,
\end{multline}
where
\begin{align}
    \omega_{1x}(t) &= \omega_1(t) \cos(\phi(t)-\omega_\mathrm{c}t),
    \\
    \omega_{1y}(t) &= \omega_1(t) \sin(\phi(t)-\omega_\mathrm{c}t),
\end{align}
with $\omega_1(t)$ and $\phi(t)$ being the amplitude and phase of the oscillatory control field. The dipolar coupling term, $\omega_\perp$, is proportional to $1/r^3$, where $\boldsymbol{r}$ is the distance vector between the two spins, and $\theta$ is the angle between $\boldsymbol{r}$ and the external magnetic field.

To calculate the signal of the entire sample, we consider a set of discretized sample points that represents all possible spin pairs. These spin pairs consist of a spin of resonant frequency $\omega_\mathrm{A}$, its coupled spin of resonant frequency $\omega_\mathrm{B}$, and the angle $\theta$ between their interspin vector and the magnetic field $B_0$. Each of these spin pairs has a corresponding probability, $p = P(\omega_\mathrm{A}; B_0)P(\omega_\mathrm{B};B_0)\sin\theta$, where $\theta \in [0,\pi/2]$, and the sum of all probabilities is normalized. For the sake of simplicity, we take all pair distances to be the same.

Each spin pair is governed by the Hamiltonian Eq.~\eqref{eq:Hamiltonian} and we can obtain the effect of a given pulse sequence by solving the Schr\"{o}dinger equation for the propagator $\hat{U}$,
\begin{equation}\label{eq:Schrodinger}
\text{i}\dot{\hat{U}}^i = \hat{H}^i(t)\hat{U}^i,
\end{equation}
for the ensemble of spin pairs, indexed by $i$, with initial condition $\hat{U}^i(t=0)=\mathbb{1}$, where $\mathbb{1}$ is the identity matrix. For each of the four pulses shown in the top panel of Fig.~\ref{fig:1} we obtain the corresponding propagators, $\hat{U}_1^i,\hat{U}_2^i,\hat{U}_3^i,\hat{U}_4^i$. Combining these propagators with the free-evolution propagators forms the total propagator of a given spin pair for the entire DEER sequence,
\begin{multline}\label{eq:total_propagator}
\hat{U}_\mathrm{tot}^i(t_\mathrm{d},t')
=
\hat{U}_\mathrm{free}^i(\tau_2+t'+\Delta t)
\hat{U}_4^i
\hat{U}_\mathrm{free}^i(\tau_2-t_\mathrm{d})
\hat{U}_3^i
\\
\times
\hat{U}_\mathrm{free}^i(t_\mathrm{d})
\hat{U}_\mathrm{free}^i(\tau_1)
\hat{U}_2^i
\hat{U}_\mathrm{free}^i(\tau_1)
\hat{U}_1^i,
\end{multline}
where $\tau_1$ is the length of the free-evolution period between the first and second observer pulses, $t_\mathrm{d}$ is the delay time between the first echo and the pump pulse, $\tau_2$ is the time between the first echo and the final observer pulse, such that $-\tau_1<t_\mathrm{d}\leq\tau_2$, $\Delta t$ is the time after $\tau_2$ until the peak of the transient echo (e.g., due to off-resonant driving from the pump pulse \cite{bowman2007dynamic,tait2016coherent}), and $t'$ measures the transient time from the echo peak.

The contribution to the DEER signal from a particular spin pair is then given by
\begin{equation}\label{eq:magnetization}
    V_{\mathrm{sig},i}(t_\mathrm{d},t')
    =
    V_0 \,\text{tr}
    \left(
    \hat{U}_{\text{tot}}^i(t_\mathrm{d},t')
    \hat{\rho}_0
    \hat{U}_{\text{tot}}^{i,\dag}(t_\mathrm{d},t')
    \hat{S}_+^\text{tot}
    \right),
\end{equation}
where $V_0$ is the amplitude of the signal produced by a single spin precessing in the transverse plane, and $\hat{S}_+^\text{tot} = (\hat{S}_+ \otimes \hat{\mathbb{1}})+(\hat{\mathbb{1}} \otimes \hat{S}_+)$. We take all spins to initially be in the ground state,
\begin{equation}\label{eq:rho0}
\hat{\rho}_0 = \left(\hat{\mathbb{1}}/2-\hat{S}_z^\text{A}\right)\otimes\left(\hat{\mathbb{1}}/2-\hat{S}_z^\text{B}\right).   
\end{equation}
The total DEER signal is calculated by summing over all pairs, weighted by their probabilities,
\begin{equation}\label{eq:total_magnetization}
    V_\mathrm{sig}(t_\mathrm{d},t')
    =
    \sum_i p_i V_{\mathrm{sig},i}(t_\mathrm{d},t').
\end{equation}

The common experimental implementation of $4$-pulse DEER is with monochromatic truncated Gaussian observer pulses and a truncated hyperbolic secant swept pump pulse, as shown in the top panel of Fig.~\ref{fig:1}. The Gaussian pulses have the amplitude function and phase functions
\begin{equation}\label{eq:amplitude Gaussian}
    \omega_1(t) = \omega_1 \exp\left(\frac{-4\ln(2)t^2}{\mathit{FWHM}^2}\right),
\end{equation}
\begin{equation}\label{eq:phase Gaussian}
    \phi(t) = \omega_\mathrm{center}\left(t+\frac{T_\mathrm{G}}{2}\right),
\end{equation}
where $-T_\mathrm{G}/2<t<T_\mathrm{G}/2$ and $\mathit{FWHM}$ is the full width at half maximum of the pulse in time. The hyperbolic secant pulse has the amplitude and phase functions
\begin{equation}\label{eq:amplitude swept}
    \omega_1(t) = \omega_{1}\operatorname{sech}\left(\beta t/T_\mathrm{s}\right),
\end{equation}
\begin{equation}\label{eq:phase swept}
    \phi(t) = \int_{-T_\mathrm{s}/2}^{t}\left(\omega_\mathrm{center}+\frac{\mathit{BW}}{2\operatorname{tanh(\beta/2)}} \operatorname{tanh}(\beta\tau) \right)\mathrm{d}\tau,
\end{equation}
where $-T_\mathrm{s}/2<t<T_\mathrm{s}/2$, $\mathit{BW}$ is the bandwidth of the swept pulse centered about $\omega_\mathrm{center}$, and $\beta$ is the truncation parameter.

Note that these are the pulse shapes that need to enter the spin Hamiltonian \emph{after} having passed through the resonator transfer function of Eq.~\eqref{eq:resonator_function}, so the pulse shapes must be properly pre-compensated. However, the experimental power limitation pertains prior to the resonator, so $\omega_1$ is constrained such that the required compensation for the resonator respects the amplitude limit,
\begin{equation}\label{eq:amplitude constraint}
\left|\mathcal{F}^{-1}
\left[\mathcal{F}
\left[\omega_1(t)
  \mathrm{e}^{\mathrm{i}\phi\left(t\right)}
\right]
/H(\omega)
\right]
\right|
\leq
\omega_\mathrm{max}
\end{equation}
for all $t$, where $\mathcal{F}$ denotes Fourier transformation.

In order to get a converged signal, we require around one point every MHz across the entire nitroxide spectrum, which translates to around $200$ total individual spin frequencies. For spin pairs, the total number of samples is the square of this number, meaning tens of thousands of differential equations need to be solved for a single computation of the DEER signal in Eq.~$\ref{eq:total_magnetization}$, requiring over $30$ core-hours on our computers. This number becomes even higher for the broader copper spectrum. Optimization requires many such computations as the parameters are updated, rendering optimization of the full, coupled spin-pair ensemble impractical. Instead, we first approximate the ensemble of spins as uncoupled, factoring the overall calculation into two independent ones, $\lambda$ and $\mathit{SNR}$, and carry out the optimization via the single-spin excitation profiles, then simulate the DEER signal using these optimized sequences. 

\subsection{$\mathit{MNR}$ Objective Function}
Reinterpreting the superscripts in Eq.~\eqref{eq:Schrodinger} to simply index the Larmor frequency, we solve for the four propagators that result from the four pulses in each DEER sequence, $\hat{U}_1^i$, $\hat{U}_2^i$, $\hat{U}_3^i$, $\hat{U}_4^i$, and then use Eq.~\ref{eq:total_propagator} to obtain the total evolution of a given spin packet around the peak DEER signal, $\hat{U}^i_{\text{tot}}(t_\mathrm{d}=0,t')$, temporally fixing the pump pulse. The transient signal, $V_\mathrm{sig}(t_\mathrm{d}=0,t')$, can be calculated as before from Eqs.~\ref{eq:magnetization}-\ref{eq:total_magnetization}, now using the two-level ground state density matrix, $\hat{\rho}_0=\mathbb{1}/2-\hat{S}_z$, and $\hat{S}_+ = \hat{S}_x+\text{i}\hat{S}_y$. This signal then passes through the resonator for detection,
\begin{equation}\label{eq:output_signal}
V_\mathrm{out}(t')
=
\mathcal{F}^{-1}[
H_\mathrm{res}(\omega)\cdot \mathcal{F}[
V_\mathrm{sig}(t_\mathrm{d}=0,t')
]].
\end{equation}

We re-phase the output transient signal such that the echo maximum is real,
\begin{equation}\label{eq:rephased_signal}
    V(t')= V_\mathrm{out}(t') \frac{V_\mathrm{out}(0)^*}{|V_\mathrm{out}(0)|},
\end{equation}
then calculate the $\mathit{SNR}$,
\begin{equation}\label{eq:integrated_echo}
    \mathit{SNR}=\frac{1}{\sqrt{n_0^2 T_\mathrm{box}}}\int_{-T_\mathrm{box}/2}^{T_\mathrm{box}/2} \text{Re}\left(V(t')\right)\text{d}t'.
\end{equation}

Because of the overlapping excitation profiles and the nontrivial dynamics when using swept observer pulses, the transient echoes produced are not exactly Gaussian. However, as shown in Appendix~\ref{sec:boxcar}, the optimal integration window $T_\mathrm{box}$ still appears to be well approximated by the window over which the echo decreases to $\exp \left(-1.4^2/2\right)\approx 0.38$ of its maximum.

With broadband swept observer pulses, the transient echo is narrower than with monochromatic pulses. It remains measurable, however, provided the detection bandwidth exceeds the excitation bandwidth after resonator filtering.

Finally, when simulating both the standard Gaussian and swept observer sequences, we use an $8$-step nested phase cycle \cite{gemperle1990phase, tait2016coherent}, with $(0)-(\pi)$ for the $\pi/2$ pulse and $(0)-(\pi/2)+(\pi)-(3\pi/2)$ for the first $\pi$ pulse, in order to remove all non-negligible artifacts from the transient signal.

Since our simulation neglects the coupling, we cannot directly calculate modulation depth, but we can estimate it via the excitation profiles as in Sec.~\ref{sec:idealized}, this time using the numerical excitation profiles calculated from Schr\"{o}dinger's equation instead of idealized ones. 
For the $\pi/2$ pulse, the excitation profile is the probability of rotating any given spin packet into the transverse plane of the Bloch sphere,
\begin{equation}\label{eq:Observer pi/2 Excitation Profile}
X^{\text{obs}}_1(\omega_i) =
2\left| \mathrm{tr}\!\left( \hat{U}_1^i \hat{\rho}_0 \hat{U}_1^{i\dagger} \hat{S}_+ \right) \right|
\end{equation}
where $\hat{U}_1^i$ is the propagator of the first pulse in the DEER sequence of Fig.~\ref{fig:1} on the spin packet at $\omega_i$, parameterized by $\omega_{1,\pi/2}^\text{obs}$, $\omega_\mathrm{center}^\text{obs}$, $T^\text{obs}$, and either $\mathit{FWHM}$ for the Gaussian observer sequence or $\mathit{BW}^\text{obs}$ and $\beta^\text{obs}$ for the swept observer sequence.

The excitation profile of the pump pulse is the probability that it inverts any given spin packet,
\begin{equation}\label{eq:Pump Excitation Profile}
X^\text{pump}(\omega_i)
=
\mathrm{tr}\!\left( \hat{U}_3^i\, \hat{\rho}_0\, \hat{U}_3^{i\dagger}
  \left( \tfrac{1}{2}\hat{\mathbb{1}} + \hat{S}_z \right) \right),
\end{equation}
where $\hat{U}_3^i$ is the propagator of the third pulse in the DEER sequence of Fig.~\ref{fig:1}, the swept pump pulse (Eqs.~\eqref{eq:amplitude swept}-\eqref{eq:phase swept}), parameterized by $\omega_\mathrm{center}^\text{pump},\mathit{BW}^\text{pump},T^\text{pump}$, and $\beta^\text{pump}$. Likewise, for the observer $\pi$ pulses,
\begin{equation}\label{eq:Observer Excitation Profile}
X^{\text{obs}}_{j}\left(\omega_i\right) =
\mathrm{tr}\!\left( \hat{U}_j^i\, \hat{\rho}_0\, \hat{U}_j^{i\dagger}
  \left( \tfrac{1}{2}\hat{\mathbb{1}} + \hat{S}_z \right) \right),
\end{equation}
where $j \in \{2,4\}$ indicates the $\pi$ pulse in the DEER sequence of Fig.~\ref{fig:1}, parameterized by $\omega_\mathrm{center}^\text{obs},T^\text{obs},$ and either $\mathit{FWHM}$ for the Gaussian observer sequence or $\mathit{BW}^\text{obs}$ and $\beta^\text{obs}$ for the swept observer sequence. For the Gaussian observer sequence we take $\hat{U}_{2}^i = \hat{U}_{4}^i$ while for the swept observer sequence $\hat{U}_{4}^i$ represents the composite pulse.

Finally, we construct the total observer sequence excitation profile,
\begin{equation}\label{eq:Observer Total Excitation}
    X^\text{obs} (\omega_i) = X^{\text{obs}}_1(\omega_i) X^{\text{obs}}_3(\omega_i)
    X^{\text{obs}}_4(\omega_i).
\end{equation}
The modulation depth is
\begin{equation}\label{eq:mod}
    \lambda=\sum_i p_i X^\text{pump}(\omega_i) \left(1-X^\text{obs}(\omega_i)\right).
\end{equation}

Since the swept observer pulse sequence is longer than the Gaussian observer pulse sequence, we also approximate the effect of decoherence in order to have a fair comparison,
\begin{equation}\label{eq:Cost Function}
    \mathit{MNR} =
    \lambda \cdot \mathit{SNR} \cdot  \exp \left(-T_\mathrm{tot}/T_{2\rho} \right),
\end{equation}
where $T_{2\rho}$ is the decoherence time during pulses, and $T_\mathrm{tot}$ is the total time of the observer pulses in Fig.~\ref{fig:1}, either $3T_\mathrm{G}$ for the Gaussian observer sequence or $7T_\mathrm{s}$ for the swept observer sequence. Since both pulse sequences share approximately equal free evolution times, the associated decoherence contributions from phase memory, $T_\mathrm{M}$, are similar and thus omitted from $\mathit{MNR}$.

We optimize $\mathit{MNR}$ over the pulse parameters for a specific choice of $B_0$, the static magnetic field. For the nitroxide, we choose $B_0$ such that the resonator frequency, $\omega_\mathrm{res}/2\pi=33$ GHz, aligns with the spectral maximum. For copper, we perform two separate optimizations for two different choices of $B_0$ such that the effects of orientation selectivity are minimized. The explicit calculations that show these choices are described in Appendix~\ref{sec:orientation_selectivity}. All Gaussian observer pulses are taken to have the same center frequency, width, and truncation, the amplitude of the Gaussian $\pi$ pulses are all taken to be the same, and the amplitude of the Gaussian $\pi/2$ pulse is half that of the Gaussian $\pi$ pulse. The pump pulse amplitude is chosen to be at the maximum allowed by Eq.~\eqref{eq:amplitude constraint}. Thus, for the Gaussian pulse sequence, the free parameters are
\{$\omega_{1,\pi}^\text{obs}$, 
$\omega_\mathrm{center}^\text{obs}$, $\omega_\mathrm{center}^\text{pump}$, 
$\mathit{FWHM}^\text{obs}$, $\mathit{BW}^\text{pump}$,
$T_\mathrm{G}^\text{obs}$, $T_\mathrm{s}^\text{pump}$, $\beta^\text{pump}$\}, 
where the entries denote the parameters of Eqs.~\eqref{eq:amplitude Gaussian}-\eqref{eq:phase Gaussian} for the observer pulses and Eqs.~\eqref{eq:amplitude swept}-\eqref{eq:phase swept} for the pump pulse in the top panel of Fig.~\ref{fig:1}. 

Similarly, for the swept-pulse sequence, we constrain the observer pulse time ratios to be as shown in the bottom panel of Fig.~\ref{fig:1}, and set all other parameters of the four $\pi$ observer pulses to be identical, with the amplitudes chosen to be the maximum allowed by Eq.~\eqref{eq:amplitude constraint}, so the remaining free parameters in Eqs.~\eqref{eq:amplitude swept}-\eqref{eq:phase swept} are
\{$\omega_{1,\pi/2}^\text{obs}$, 
$\omega_\mathrm{center}^\text{obs}$, $\omega_\mathrm{center}^\text{pump}$, 
$\mathit{BW}^\text{obs}$, $\mathit{BW}^\text{pump}$,
$T_\mathrm{s}^\text{obs}$, $T_\mathrm{s}^\text{pump}$, $\beta^\text{obs}$, $\beta^\text{pump}$\}. We again emphasize that these parameterize the pulses \emph{as seen by the spins}, and the pulse shapes actually generated by an arbitrary waveform generator must be pre-compensated for any distortions introduced by the experimental transfer chain.

\section{Optimization Results}\label{sec:results}

We now optimize the $\mathit{MNR}$ of Eq.~\eqref{eq:Cost Function} for Gaussian and swept observer pulse sequences, subject to the amplitude constraint of Eq.~\eqref{eq:amplitude constraint}, in order to determine the improvement $\mathit{MNR}_\mathrm{s}/\mathit{MNR}_\mathrm{G}$. We do so for both nitroxide and copper examples, taking $\omega_\mathrm{max}/2\pi=40$ MHz, $Q_\mathrm{L}=200$, and $\omega_\mathrm{res}/2\pi = 33$ GHz, and constraining the time length of each of the individual swept pulses to be $\leq 300$ ns, just as in the previous section. We estimate $T_{2\rho}=10~\mu$s to be a reasonable choice, since $T_\mathrm{m} \approx 4~\mu$s is realistic for both nitroxide \cite{yang2015saturation,haugland2016tuning} and copper \cite{hofmann2022use}, and $T_{2\rho}$ may be $2-3$ times longer \cite{lenjer2025electron}. We also choose free evolution periods of $\tau_1 = 0.1~\mu$s, and $\tau_2=10~\mu$s.

We numerically solved the ensemble of Schr\"{o}dinger's equations in parallel on cluster computing resources with the Bogacki--Shampine method (BS5) as implemented in the Julia package DifferentialEquations.jl \cite{rackauckas_universal_2021}. We optimized $\mathit{MNR}$ via the BFGS method using the packages DiffEqFlux.jl, Zygote.jl, and Optim.jl \cite{innes_dont_2019}. The optimizations were terminated upon the condition that the norm of the gradient of the objective function was less than $10^{-8}$. We used $20$ random initial seeds per optimization. The optimized pulse shapes and code for both Sec.~\ref{sec:idealized} and Sec.~\ref{sec:realistic} are publicly available (see Data availability).

Each optimization took between $20$ and $200$ steps and on average $400$ core-hours to complete. For the $20$ initial seeds, about a quarter of them produced an $\mathit{MNR}$ within $5\%$ of the best one.

\subsection{Nitroxide}\label{sec:nit_optimization}

In our first example, we optimize pulses with the same nitroxide spectrum as before, produced by the parameters in Table~\ref{tab:spin_params}, along with $B_0=1.174$ T, to align the spectral maximum with the resonator frequency.
\begin{figure}
  \centering
  \includegraphics{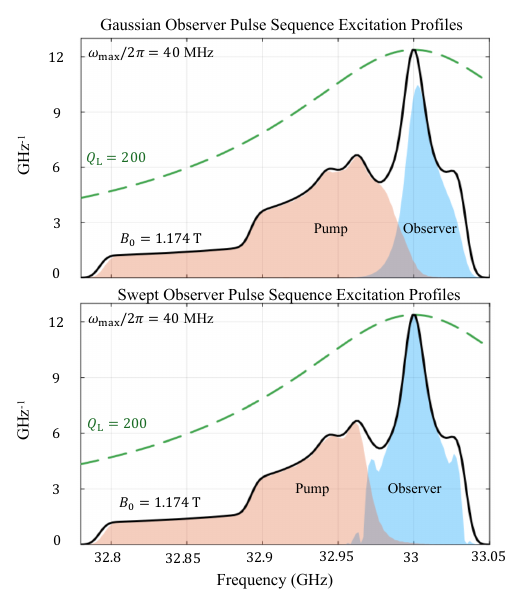}
  \caption{Q-band nitroxide spectrum (black) with optimized
pump and observer excited spin densities for monochromatic
Gaussian (top) and swept (bottom) observer pulses. The green dashed line indicates $|H_\mathrm{res}|$. Parameters are listed in Table~\ref{tab:spin_params}.}
  \label{fig:6}
\end{figure}
\begin{table}[h]
\begin{tabular}{|c|c|c|c|} 
\hline
Quantity & Nitroxide & Copper & Copper \\
\hline
$B_0$ (T) & $1.174$ & $1.131$ & $1.098$\\
\hline
$T_\mathrm{G}^\text{obs}$ (ns) & $12.6$ & $12.6$ & $12.6$\\ 
$\omega_{1,\pi}^\text{obs}/2\pi$ (MHz) & $40$ & $40$ & $40$\\ 
$\omega_\mathrm{center}^\text{obs}/2\pi$ (GHz) & $33.01$ & $33.02$ & $33.05$\\ 
$\mathit{FWHM}^\text{obs}$ (ns) & $100$ & $100$ & $100$\\ 
$T_\mathrm{s}^\text{pump}$ (ns) & $273$ & $300$ & $300$\\  
$\omega_{\text{center}}^\text{pump}/2\pi$ (GHz) & $32.89$ & $32.85$ & $32.87$\\
$\beta^\text{pump}$ & $2.44$ & $2.13$ & $2.25$\\
$\mathit{BW}^\text{pump}/2\pi$ (MHz) & $200$ & $302$ & $310$\\
\hline
\end{tabular}

\caption{\label{Table2} Optimal parameters for the Gaussian observer pulse sequence for the nitroxide spectrum, the copper spectrum, and the high-frequency tail of the copper spectrum.}
\end{table}
\begin{table}[h]
\begin{tabular}{|c|c|c|c|} 
\hline
Quantity & Nitroxide & Copper & Copper \\
\hline
$B_0$ (T) & $1.174$ & $1.131$ & $1.098$\\
\hline
$T_\mathrm{s}^\text{obs}$ (ns) & $140$ & $152$ & $155$\\ 
$\omega_{1,\pi/2}^\text{obs}/2\pi$ (MHz) & $4.85$ & $9.92$ & $9.04$ \\ 
$\omega_\mathrm{center}^\text{obs}/2\pi$ (GHz) & $33.00$ & $33.01$ & $33.01$\\ 
$\beta^\text{obs}$ & $3.17$ & $2.26$ & $2.21$\\ 
$\mathit{BW}^\text{obs}/2\pi$ (MHz) & $76$ & $271$ & $221$\\ 
$T_\mathrm{s}^\text{pump}$ (ns) & $280$ & $300$ & $298$\\  
$\omega_{\text{center}}^\text{pump}/2\pi$ (GHz) & $32.88$ & $32.76$ & $32.78$\\
$\beta^\text{pump}$ & $2.50$ & $2.89$ & $3.01$\\
$\mathit{BW}^\text{pump}/2\pi$ (MHz) & $185$ & $251$ & $258$\\
\hline
\end{tabular}

\caption{\label{Table3} Optimal parameters for the swept observer pulse sequence for the nitroxide spectrum, the copper spectrum, and the high-frequency tail of the copper spectrum.}
\end{table}

The optimized excitation profiles of the observer sequence along with the pump pulse for the Gaussian and swept observer sequences are shown in Fig.~\ref{fig:6} in the same way as for the simpler estimated optimization of Fig.~\ref{fig:3}. The corresponding pulse parameters are given in Tables~\ref{Table2} and \ref{Table3}. The optimal $\mathit{MNR}$ values are $\mathit{MNR}_\mathrm{G}=20.4\,V_0/\sqrt{n_0^2\cdot \mathrm{MHz}}$ and $\mathit{MNR}_\mathrm{s}=22.2\,V_0/\sqrt{n_0^2\cdot \mathrm{MHz}}$, i.e., a $9\%$ improvement for swept pulses. This is in reasonable agreement with the heuristic estimate  of $13 \%$ for this scenario in Sec.~\ref{sec:idealized}. Indeed, from the excitation profiles in Fig.~\ref{fig:6}, it is clear that the improvement is minor for exactly the reasons already discussed in Sec.~\ref{sec:idealized}: the Gaussian pulse has just enough available power (and hence bandwidth) to excite nearly the optimal portion of spins. It should be noted that the $\mathit{FWHM}$ value of $100$ ns is the maximum allowed for $\mathit{FWHM}$. Therefore, $\mathit{FWHM}^\text{obs}=100$ ns and $\omega_{1,\pi}^\text{obs}/2\pi=40$ MHz indicate that the Gaussian observer pulses are operating at the limit.

From the values of $\mathit{MNR}$, we can break down the performance into the three individual factors appearing in Eq.~\eqref{eq:Cost Function}. First, the signal-to-noise ratios: $\mathit{SNR}_\mathrm{G}=33.5\,V_0/\sqrt{n_0^2\cdot \mathrm{MHz}}$ and $\mathit{SNR}_\mathrm{s}=47.0\,V_0/\sqrt{n_0^2\cdot \mathrm{MHz}}$. As is clear with the swept pulse approach, the gain in overall $\mathit{MNR}$ comes exclusively from the gain in $\mathit{SNR}$ due to the ability to create wider excitation profiles, leading to a $40\%$ improvement in $\mathit{SNR}$. As a result of the narrower excitation bandwidth of the observer pulse, the Gaussian observer sequence uses a larger pump bandwidth of $200$ MHz compared to the $185$ MHz bandwidth of the swept observer pulse approach. This tradeoff is shown in the values of the modulation depth, $\lambda_\mathrm{G}=0.610$ and $\lambda_\mathrm{s}=0.521$. Obviously, the swept-pulse approach takes longer, leading to more decoherence, giving $\exp(-T_\mathrm{tot}/T_{2\rho})$ factors of 0.996 and 0.906 for the Gaussian and swept observer sequences, respectively.

\subsection{Copper}

Since the copper spectrum is broader than the resonator bandwidth ($\approx 200$ MHz), even the swept pulses only have enough power to excite a small region of the spectrum, as in the heuristic discussion of Eq.~\eqref{eq:BW_constraint}. However, exciting only a small region leads to orientation selection effects \cite{casto2023store,hasanbasri2024orientational} that complicate the DEER analysis.
Multiple DEER experiments at different fields can average out these orientation selection effects. This is the case regardless of whether one uses Gaussian or swept pulses. By fully accounting for orientational effects we find that two experiments at 1.131 T and 1.098 T are sufficient for an exemplary dHis-Cu(II) spin label, which is shown in Appendix~\ref{sec:orientation_selectivity}. Since swept observer pulses can excite more spins across the spectrum than Gaussian pulses, more orientations could potentially be sampled, leading to less orientation selectivity effects in the final DEER signal. However, for our Cu(II) spectrum and power constraint, the swept observer pulses do not reduce orientation selection. The mapping between frequency and orientation $\theta_g$ is set mainly by the $g$-anisotropy, which spreads the spectrum over several GHz. In the $g_\perp$ region the hyperfine splitting is small, so both the Gaussian and the swept observers already excite several overlapping $m_I$ lines, which correspond to similar values of $\theta_g$. The larger bandwidth of the swept pulses therefore widens the excited range of $\theta_g$ only slightly compared with the full range spanned by the spectrum, and the sampled dipolar angles are nearly the same for both sequences. The benefit of the swept observer pulses thus comes from the larger $\mathit{MNR}$ rather than from reduced orientation selection.

\begin{figure}
  \centering
  \includegraphics{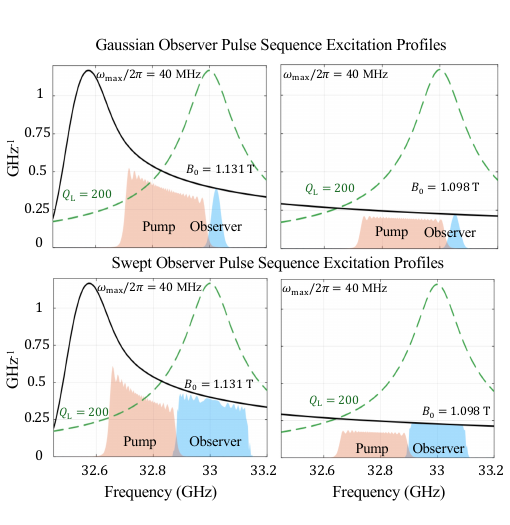}
  \caption{Q-band copper(II) spectrum (black) with optimized pump and observer excited spin densities for monochromatic Gaussian (top) and swept (bottom) observer pulses, at 1.131 T (left) and 1.098 T (right). The green dashed line indicates $|H_\mathrm{res}|$. Spin Hamiltonian parameters are listed in Table~\ref{tab:spin_params}.}
  \label{fig:7}
\end{figure}

We optimized the pulse shapes at two optimized field positions, as shown in Fig.~$\ref{fig:7}$, the plotted regions spanning around $800$ MHz. The figure shows the optimized excitation profiles of the observer sequence and the pump pulse for the Gaussian and swept observer sequences, and the corresponding pulse parameters are listed in Tables \ref{Table2} and \ref{Table3}. The plots show that none of the pump pulses achieve complete excitation across their excitation bands. This is due to the power limitation relative to the spectral bandwidth. The optimization therefore balances bandwidth and excitation efficiency to maximize the area under the profile. For the Gaussian observer pulses, both $\mathit{FWHM}$ and $\omega_{1,\pi}^\text{obs}$ are at their limits, again due to the power constraint.

At 1.131 T (left panels in Fig.~\ref{fig:7}), the optimal $\mathit{MNR}$ values are $\mathit{MNR}_\mathrm{G}=0.197\,V_0/\sqrt{n_0^2\cdot \mathrm{MHz}}$ and $\mathit{MNR}_\mathrm{s}=0.280\,V_0/\sqrt{n_0^2\cdot \mathrm{MHz}}$, i.e., a $42\%$ improvement for swept pulses, in agreement with the heuristic estimate for this scenario in Sec.~\ref{sec:idealized}. These values are much lower than those for the nitroxide spectrum because these pulses are only able to cover about $10\%$ of the entire copper spectrum.

Compared with the Gaussian observer sequence, the swept sequence excites substantially more observer spins, at the cost of exciting slightly fewer pump spins. Separating the performance into the three factors in Eq.~\eqref{eq:Cost Function} as before, the $\mathit{SNR}$ values are $\mathit{SNR}_\mathrm{G}=2.0\,V_0/\sqrt{n_0^2\cdot \mathrm{MHz}}$ and $\mathit{SNR}_\mathrm{s}=3.8\,V_0/\sqrt{n_0^2\cdot \mathrm{MHz}}$. Thus, the $\mathit{MNR}$ improvement comes exclusively from the $\mathit{SNR}$ gain (almost a $100\%$ improvement). The Gaussian approach produces a higher modulation depth because its pump pulses are closer to the center of the resonator, where they excite more spins: $\lambda_\mathrm{G}=0.10$, compared with $\lambda_\mathrm{s}=0.082$. Finally, the decoherence factors are 0.996 and 0.899 for the Gaussian and swept observer sequences respectively, penalizing the latter.

We observe similar results at 1.098 T, where the in-band spectrum is relatively flat (Fig.~\ref{fig:7}, right plots). Switching from Gaussian to swept pulses increases $\mathit{MNR}$ by $44\%$ (from $0.07\,V_0/\sqrt{n_0^2\cdot \mathrm{MHz}}$ to $0.10\,V_0/\sqrt{n_0^2\cdot \mathrm{MHz}}$). These values are smaller than at 1.131 T due to the lower spectral density. Breaking down the performance, we find a significant improvement in $\mathit{SNR}$ ($2.2\,V_0/\sqrt{n_0^2\cdot \mathrm{MHz}}$ vs.~$1.1\,V_0/\sqrt{n_0^2\cdot \mathrm{MHz}}$), a decrease in modulation depth (0.051 vs.~0.064), and a greater decoherence penalty (0.897 vs.~0.996).

\subsection{DEER Simulation}

For the optimal pulse shapes at 1.131 T and 1.098 T, we simulated the orientation-selective four-pulse DEER signal for hGSTA1-1 (PDB: 1K3L), with Cu(II)-NTA labels attached at the engineered di-histidine sites K211H/E215H on each chain. In principle, the four rotamer pair combinations, shown in Appendix~\ref{sec:orientation_selectivity}, have distinct Cu--Cu distances and dipolar vectors. For simplicity, however, we use a single representative distance of $r_\mathrm{AB} = 5.29$ nm for all combinations, and used the inter-spin unit vector $\hat{\boldsymbol{r}}_\mathrm{AB}$ derived from the PDB coordinates as described in Appendix~\ref{sec:orientation_selectivity}.

\begin{figure}
  \centering
  \includegraphics{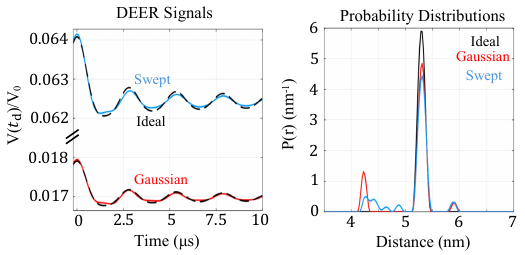}
  \caption{Left: the simulated DEER signals of the copper sample for the optimized Gaussian and swept observer pulse sequences with the respective idealized DEER traces. Right: the recovered probability distributions for the idealized, Gaussian observer, and swept observer pulse sequences.}
  \label{fig:8}
\end{figure}

For this distance, the accumulated phase from the dipolar interaction during any pulse is small, $\omega_\perp T_\text{max} \ll1$. We therefore simulate the DEER signal using the optimized excitation profiles of the observer and pump pulses for both Gaussian and swept observer sequences (Fig.~\ref{fig:7}), rather than solving the ensemble of coupled spin-pair Schr\"{o}dinger equations. 
We also neglect noise and decoherence, which would slightly affect the absolute modulations of each individual signal, but not the probability distributions of Fig.~\ref{fig:8}. 

At short distances ($r<1.5$~nm), strong dipolar coupling can cause phase distortions in the observer spins because pump spins at different frequencies are inverted at different times~\cite{spindler2013broadband,endeward_implementation_2023}. A composite swept pump pulse, analogous to the composite observer pulse, could potentially compensate for these distortions. A detailed analysis is complicated because, in this regime, the dipolar coupling becomes comparable to both the separation between the observer and pump frequencies and the drive strength $\omega_1$ ($\omega_\perp/2\pi\approx15$~MHz at 1.5~nm). The pseudo-secular (flip-flop) terms can then no longer be averaged away, and the usual weak-coupling approximation $\hat H_\mathrm{dd}\approx\omega_\mathrm{dd}\hat S_z^\mathrm{A}\hat S_z^\mathrm{B}$ breaks down and the pulses would have to be simulated with the full coupled-spin Hamiltonian. 

Assuming a powder average, we sample orientations of the protein frame relative to the lab frame on a spherical quadrature grid of $(\phi_\mathrm{P}, \theta_\mathrm{P})$. For each orientation and for each of the 16 possible combinations of nuclear spin-3/2 projections, $(m_I^\mathrm{A}, m_I^\mathrm{B})$, we calculate the fraction of spin pairs in which one spin is excited by the observer pulses and the other by the pump pulse. This fraction is
\begin{equation}\label{eq:modulated_weight}
w_\mathrm{mod} =
X_\mathrm{obs}(\omega_\mathrm{A})\,
X_\mathrm{pump}(\omega_\mathrm{B})
+
X_\mathrm{obs}(\omega_\mathrm{B})\,
X_\mathrm{pump}(\omega_\mathrm{A}).
\end{equation}
The fraction of spin pairs that refocus but do not cause echo modulation, due to both spins being excited by the observer pulses and not the pump pulse, is
\begin{multline}\label{eq:unmodulated_weight}
w_\mathrm{unmod} =
X^\mathrm{obs}(\omega_\mathrm{A})
\bigl(1 - X^\mathrm{pump}(\omega_\mathrm{A})\bigr) \\
+
X^\mathrm{obs}(\omega_\mathrm{B})
\bigl(1 - X^\mathrm{pump}(\omega_\mathrm{B})\bigr).
\end{multline}
The time-domain DEER signal is then
\begin{multline}\label{eq:approx_DEER_signal}
V(t_\mathrm{d}) = \frac{V_0}{32}\sum_{\phi_\mathrm{P},\theta_\mathrm{P}}\sin\theta_\mathrm{P}\,\Delta\phi_\mathrm{P}\,\Delta\theta_\mathrm{P} \sum_{m_I^\mathrm{A}, m_I^\mathrm{B}} \biggl[  w_\mathrm{unmod}
\\
+ w_\mathrm{mod}\cos\bigl(\omega_\perp(r_\mathrm{AB})\left(1 - 3\cos^2\theta_\mathrm{DD}\right)\,t_\mathrm{d}\bigr)\biggr],
\end{multline}
where the factor of $1/32$ is a normalization constant, counting both spins in each of the $16$ combinations of the two nuclear spin-3/2 projections, such that the maximum possible signal per spin pair is $V_0$, corresponding to both spins being refocused regardless of orientation. The dipolar frequency is 
\begin{equation}
\omega_\perp(r)
=
\frac{\mu_0}{4\pi}
\frac{g_\mathrm{e}^2 \mu_\mathrm{B}^2}{\hbar r^3}
\end{equation}
and $\theta_\mathrm{DD}$ is the angle between the external magnetic field and the inter-spin vector in the protein frame defined by $\left( \phi_\mathrm{P}, \theta_\mathrm{P} \right)$ (see Appendix~\ref{sec:protein_frame}).

The simulation averages over all four rotamer pair combinations with their weights given in Table~\ref{tab:rotamers}, and over $500$ conformers sampled from Gaussian distributions centered on each rotamer orientation with a standard deviation of $10^\circ$ \cite{gamble2018use,hasanbasri2023efficient,casto2024peldor}. The signal is averaged over both optimal magnetic-field values. The  left panel of Fig.~\ref{fig:8} shows the results for both the Gaussian and swept observer sequences. The black dotted curves show the renormalized ideal signals, scaled to match the amplitudes and modulation depths of corresponding signals. The differences reveal orientational selectivity effects.

The distance distribution $P(r)$ is extracted from the simulated DEER signal using Tikhonov regularization \cite{chiang2005determination,fabregas2020deerlab}. The pure dipolar signal is isolated by removing the unmodulated baseline and normalizing,
\begin{equation}\label{eq:adjusted_DEER}
F(t) = \frac{V(t) - (1-\lambda)V(0)}{\lambda V(0)}.
\end{equation}
The dipolar kernel relating $F(t)$ to the distance distribution is
\begin{equation}\label{eq:kernel}
K(t, r) = \int_0^{\pi/2} \cos\!\left(\omega_\perp(r)\left(1-3\cos^2(\theta)\right)\,t\right)\sin\theta\,\mathrm{d}\theta,
\end{equation}
The distance distribution is then found by minimizing
\begin{equation}\label{eq:regularization}
\left\|KP - F\right\|^2 + \alpha^2\left\|LP\right\|^2,
\end{equation}
subject to $P(r) \geq 0$, where $L$ is the second-difference operator enforcing smoothness and $\alpha$ is the regularization parameter. We use a fixed value of $\alpha = 3$. The distance axis spans $r \in [3.5, 7]$~nm with 150 uniformly spaced points. The final probability distributions of the idealized DEER signal along with
the Gaussian and swept observer sequence DEER signals are plotted in the right panel of
Fig.~\ref{fig:8}.

From Fig.~\ref{fig:8}, it is clear that using only two magnetic fields to reduce orientation selectivity leaves some deviation from the fully orientationally averaged signal for both the swept and Gaussian observer sequences, with the signal picking up some higher-frequency terms. In the recovered probability distributions, the swept observer sequence's peak is $92\%$ of the Gaussian observer sequence's peak at the average coupling distance, which slightly tempers the large improvement in absolute modulation.

\section{Conclusion}\label{sec:conclusion}

In this paper, we introduced BERTS DEER, a modified four-pulse DEER sequence that uses swept observer pulses to broaden the observer excitation bandwidth. We developed a computationally efficient heuristic for estimating the maximum achievable modulation-to-noise ratio with this sequence relative to the standard Gaussian observer pulse sequence. This allowed us to characterize the expected gain over a wide range of experimental scenarios. For the narrower nitroxide spectrum, the improvement is limited to around $13\%$ in most practical scenarios. For the broader copper spectrum, the gains can be much larger, reaching nearly $45\%$ under current practical conditions.

Explicit spin dynamics calculations for an uncoupled spin system, using a specific resonator quality factor and available microwave power, confirmed these predictions and provided details about the excitation bands and the trade-off between excitation bandwidth and efficiency. Simulation of the full coupled system further showed that the weak dipolar coupling does not alter the overall picture.

Although our analysis focused on four-pulse DEER, 1:2:1 composite swept refocusing pulses may also improve the modulation-to-noise ratio for five- or seven-pulse DEER \cite{borbat2013improved,spindler2015carr}. These results demonstrate a pathway towards substantially improving DEER performance for broadband spectra. 

\section*{Data availability}
The code and data for this article, including the optimized pulse shapes, the code for the modulation-to-noise ratio estimates and spin-dynamics simulations, and the data used to generate the figures, are available at Zenodo at \url{https://doi.org/10.5281/zenodo.23249982}.

\begin{acknowledgements}
This work was in part supported by NIH grant GM151956 (S.S.).  This work used the Advanced Research Computing at Hopkins (ARCH) core facility (rockfish.jhu.edu) through allocation XSEDE-PHY230011 from the Advanced Cyberinfrastructure Coordination Ecosystem: Services \& Support (ACCESS) program \cite{ACCESS}, which is supported by National Science Foundation grants \#2138259, \#2138286, \#2138307, \#2137603, and \#2138296. This work also used the UMBC High Performance Computing Facility (HPCF), which is supported by the NSF through the MRI program (Grant Nos.~CNS-0821258, CNS-1228778, OAC-1726023, and CNS-1920079) and the SCREMS program (Grant No.~DMS-0821311), with additional substantial support from the University of Maryland, Baltimore County (UMBC).
\end{acknowledgements}

\clearpage
\onecolumngrid
\appendix

\section{Magnetic Field Optimization}\label{sec:orientation_selectivity}

Here we describe the optimization of the magnetic fields to minimize orientation selectivity, resulting in the two values ($1.131$ T and $1.098$ T) used in Fig.~\ref{fig:7}, along with the calculation of the DEER signal and probability distributions used in Fig.~\ref{fig:8}. The system modeled is the homodimeric glutathione transferase hGSTA1-1 (PDB: 1K3L), doubly labeled with Cu(II)-NTA at the engineered di-histidine sites K211H/E215H on each chain.

\subsection{Spin Hamiltonian}

Each copper(II) center is modeled as an electron spin $S=1/2$ coupled to a $^{63}$Cu nucleus of spin $I=3/2$. The corresponding spin Hamiltonian for one center is
\begin{equation}
\hat{H}
=
\mu_\mathrm{B}\boldsymbol{B}_0 \cdot \boldsymbol{g} \cdot \hat{\boldsymbol{S}}
+
\hat{\boldsymbol{S}} \cdot \boldsymbol{A} \cdot \hat{\boldsymbol{I}}.
\end{equation}
We take the $\boldsymbol{g}$ and $\boldsymbol{A}$ tensors to be axially symmetric, with their principal values as listed in Table~\ref{tab:spin_params}. The two tensors are collinear and define the local molecular frame. The orientation of the static magnetic field $\boldsymbol{B}_0$ in the molecular frame is given by $\hat{\boldsymbol{B}}_0 = (\sin\theta,0,\cos\theta)$, with the polar angle $\theta$ between the static magnetic field and the molecular $z$ axis.

In the high-field limit, the four EPR transition frequencies for $m_\mathrm{I} \in \{-\frac{3}{2},-\frac{1}{2},\frac{1}{2},\frac{3}{2}\}$ are
\begin{equation}
\omega_{A,B}(\theta,m_\mathrm{I})
=
\hbar^{-1}
\left(
\mu_\mathrm{B} B_0
g_\text{eff}(\theta)
+
m_\mathrm{I} A_\text{eff}(\theta)
\right),
\end{equation}
where $A,B$ indicate either spin label. The effective $g$ factor is
\begin{equation}
g_\text{eff}(\theta)
= \hat{\boldsymbol{B}}_0\cdot\boldsymbol{g}
= \sqrt{g_\perp^2\sin^2\theta + g_\parallel^2\cos^2\theta}
\end{equation}
and the effective hyperfine coupling is
\begin{equation}
A_\text{eff}(\theta)
= \frac{1}{g_\text{eff}(\theta)}\sqrt{g_\perp^2 A_\perp^2\sin^2\theta + g_\parallel^2 A_\parallel^2\cos^2\theta}.
\end{equation}
To simulate linewidth broadening, each transition frequency is broadened into a Gaussian with a FWHM of $\Delta\nu = 100$~MHz.

\subsection{Protein Frame and Rotamer Geometry}\label{sec:protein_frame}

To calculate resonance frequencies given an orientation of the spin pair, we use a protein-fixed frame P. The $z$ axis of this frame is defined as parallel to the inter-spin dipolar vector $\boldsymbol{r}_\mathrm{AB}$, which in Cartesian coordinates is
\begin{equation}
\hat{\boldsymbol{r}}_\mathrm{AB} = (-0.7098,\ -0.5946,\ 0.3777),
\end{equation}
obtained from the 1K3L crystal structure. The Cu--Cu distance is $r_\mathrm{AB} = 5.2949$~nm, giving a dipole coupling constant of
\begin{equation}
\omega_\perp/2\pi = \frac{\mu_0}{4\pi}\frac{g_\mathrm{e}^2\mu_\mathrm{B}^2}{\hbar r_\mathrm{AB}^3} = 0.397\ \mathrm{MHz}.
\end{equation}

The orientation of each spin within the protein frame is parameterized by polar angles $(\phi, \theta)$ defining the direction of the $g_\parallel$ axis. Since all tensors are axially symmetric, resonance frequencies are independent of the third Euler angle $\chi$, giving $\chi_\mathrm{A}=\chi_\mathrm{B}=0$.

The spin label orientations are obtained using the open-source Python package chiLife \cite{tessmer2023chilife}, applied to the K211H/E215H di-histidine sites of the 1K3L crystal structure. Steric filtering against the crystal structure is performed to remove configurations that overlap with the protein, and the surviving rotamer weights are determined by the energy of each configuration. This procedure yielded two rotamer configurations at site A and two at site B, as listed in Table~\ref{tab:rotamers}. The four rotamer pair combinations are,

\begin{table}[h]
\centering
\begin{tabular}{ccccc}
\hline
Site & Residues & $\phi$ & $\theta$ & Weight \\
\hline
A & K211H/E215H & $-178.73^\circ$ & $17.76^\circ$ & 0.588 \\
  &             & $-167.31^\circ$ & $19.75^\circ$ & 0.412 \\
B & K211H/E215H & $15.18^\circ$   & $72.72^\circ$ & 0.647 \\
  &             & $-19.88^\circ$  & $51.48^\circ$ & 0.353 \\
\hline
\end{tabular}
\caption{Rotamer configurations for the Cu(II)-NTA label at each di-histidine site of hGSTA1-1 (PDB: 1K3L), obtained from chiLife. The angles $(\phi,\theta)$ define the direction of the $g_\parallel$ axis in the protein frame P.}
\label{tab:rotamers}
\end{table}

The orientation of the magnetic field in the protein frame is given by
\begin{equation}
\hat{\boldsymbol{z}}^\mathrm{P}
=\left(
\sin\theta_\mathrm{P}\cos\phi_\mathrm{P},\ \sin\theta_\mathrm{P}\sin\phi_\mathrm{P},\
\cos\theta_\mathrm{P}
\right),
\end{equation}
where $\theta_\mathrm{P} \in [0,\pi/2]$ and $\phi_\mathrm{P} \in [0,2\pi]$. The dipolar angle is
\begin{equation}
\theta_{\mathrm{DD}}
=
\arccos\!\left(|\hat{\boldsymbol{B}}_0 \cdot \hat{\boldsymbol{r}}_\mathrm{AB}|\right).
\end{equation}

Since copper spin labels are generally conformationally stiff \cite{gamble2018use,hasanbasri2023efficient,casto2024peldor}, we model the distribution of possible orientations as Gaussians centered on each rotamer with a standard deviation of $10^\circ$ in both $\phi$ and $\theta$. For the field optimization, $5000$ samples are drawn from the joint distribution of the two sites, with each sample assigned a random molecular orientation drawn uniformly over the sphere. 

\subsection{Excitation Profiles}

As in Sec.~\ref{sec:idealized}, we use idealized rectangular excitation profiles for the swept observer sequence and swept pump pulse,
\begin{equation}
X_\text{s}(\omega; \omega_\text{center}, BW_\text{s})=
\begin{cases}
1 & |\omega-\omega_\text{center}| \leq BW_\text{s}/2\\
0 & \text{otherwise}
\end{cases}.
\end{equation}
For the subsequent optimization, we fix the bandwidth of both observer and pump pulse to be $BW_\text{s}=200$~MHz and the observer pulse to be centered at $\omega_\text{center}^\text{obs}=33$~GHz, the same as the center of the resonator. The center of the pump pulse is centered $200$~MHz lower, at $\omega_\text{center}^\text{pump}=32.8$~GHz. Fixing the bandwidths to $200$~MHz is an arbitrary choice, but when comparing to the actual optimized pulse shapes shown in Fig.~\ref{fig:7}, the choice seems reasonable. For the comparison to Gaussian observer pulses, we again use a Gaussian excitation profile as in Sec.~\ref{sec:idealized},
\begin{equation}
    X_\text{G}(\omega; \omega_\text{center}, BW_\text{G})=\exp \left(- \frac{(\omega-\omega_\text{center})^2}{BW_\text{G}^2} \right),
\end{equation}
setting $\omega_\text{center}=33$~GHz and $BW_\mathrm{G}=50$~MHz. For the pump pulse, we use the same conditions as for the swept observer sequence. Again, the choice of parameters is relatively arbitrary, but we find close agreement when actually simulating the pulse shapes with a resonator transfer function and power constraint shown in Fig.~\ref{fig:7}.

\subsection{Pairwise Contribution to Orientation Selection}

With the spectrum and excitation profiles defined, we now look to model the DEER signal as a function of $\theta_\mathrm{DD}$. Ideally, all spin orientations are excited with equal probability, such that the orientation distribution is proportional to $\sin\theta_\mathrm{DD}$. To quantify this, we use a counting argument. We sum up all configurations where one spin is excited by the observer pulse only and the other by the pump pulse only:
\begin{align}
P_\text{DEER}(\phi_\mathrm{P},\theta_\mathrm{P}) =
\sum_{m_I^\mathrm{A},m_I^\mathrm{B}}
\bigg[
&X_\text{obs}\left(\omega_\mathrm{A}\right)
\left(1-X_\text{pump}\left(\omega_\mathrm{A}\right)\right)
X_\text{pump}\left(\omega_\mathrm{B}\right)
\left(1-X_\text{obs}\left(\omega_\mathrm{B}\right)\right)
+
\\
&
X_\text{obs}\left(\omega_\mathrm{B}\right)
\left(1-X_\text{pump}\left(\omega_\mathrm{B}\right)\right)
X_\text{pump}\left(\omega_\mathrm{A}\right)
\left(1-X_\text{obs}\left(\omega_\mathrm{A}\right)\right)
\bigg],
\end{align}
where $X_\text{obs}$ and $X_\text{pump}$ are defined as above for either the swept pulses, $X_\mathrm{s}$, or the Gaussian pulses, $X_\mathrm{G}$. For each orientation $(\phi_\mathrm{P},\theta_\mathrm{P})$ there are $16$ possible frequency pairs ($m_I = -3/2,-1/2,+1/2,+3/2$ for each of sites A and B). Using this equation, we sum over all possible orientations, weighting according to the spherical measure, giving us the final equation,
\begin{equation}
P_\text{exp}(\theta_\mathrm{DD};B_0)=\int_{0}^{\pi/2}\int_0^{2\pi} P_\text{DEER}(\phi_\mathrm{P}',\theta_\mathrm{P}') \sin\theta_\mathrm{P}' \mathrm{d}\phi_\mathrm{P}' \mathrm{d}\theta_\mathrm{P}',
\end{equation}
dependent upon the specific choice of the static magnetic field, $B_0$. Practically, the integral is evaluated using numerical quadrature, with $\phi_\mathrm{P}$ and $\theta_\mathrm{P}$ sampled at $5^\circ$ intervals.

\subsection{Orientation Optimization}

In order to now optimize the magnetic field to minimize orientation selection, we calculate the individual $P_\text{exp}(\theta_\mathrm{DD})$ curves for a range of $B_0$ values that ensure that the probability density of the spectrum at $33$~GHz, where the observer pulse is centered, is nonzero. With this table of $P_\text{exp}(\theta_\mathrm{DD};B_0)$ values, we can minimize orientation selectivity for any number of experiments, $N$, by combining the results from multiple magnetic field values and normalizing the total function,
\begin{equation}
P_\text{tot}(\theta_\mathrm{DD})= \frac{1}{Z}\sum_{i=1}^N P_\text{exp}(\theta_\mathrm{DD};B_{0,i}),
\end{equation}
where $Z$ is the normalization value, $Z=\int_0^{\pi/2}\sum_{i=1}^N P_\text{exp}(\theta_{DD}';B_{0,i})\mathrm{d}\theta_{DD}'$. Taking the norm of the difference between $P_\text{tot}(\theta_\mathrm{DD})$ and $\sin\theta_\mathrm{DD}$ gives us the final objective function value to be minimized,
\begin{equation}
\mathcal{C}=||\sin\theta_\mathrm{DD}-P_\text{tot}(\theta_\mathrm{DD})||.
\end{equation}
While one could do experiments at any number $N$ of different magnetic fields, we chose to optimize for just two magnetic fields since that has been demonstrated before to be sufficient in a copper sample \cite{hasanbasri2023efficient}. For both the swept and Gaussian observer pulse sequences, we found the optimal magnetic field values for two experiments to be 1.131~T and 1.098~T. These two magnetic field values are consequently used as the two magnetic field values to optimize the pulse shapes in Fig.~\ref{fig:7}.

\section{Boxcar Integration Window}\label{sec:boxcar}

As indicated in Sec.~\ref{sec:realistic}, during the optimization of the shaped pulses, we integrate about the transient echo peak until the echo decreases to $\exp \left(-1.4^2/2\right)$ of its peak. This integration window is equivalent to the optimal boxcar window when the echo shape is perfectly Gaussian. However, the echoes produced from both the Gaussian observer pulse sequence and swept pulse sequence are not completely Gaussian due to a combination of pulse imperfections, observer and pump pulse overlap, and resonator effects on the echo itself.

\begin{figure}
  \centering
  \includegraphics{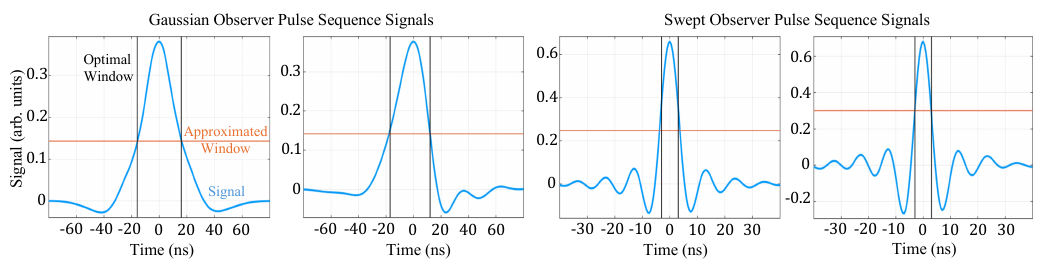}
  \caption{Two example transient echoes produced from different Gaussian observer pulse sequences on the left with two example transient echoes produced from different swept observer pulse sequences on the right. In each plot the blue line is the transient echo, the two black lines indicate the optimal boxcar integration window and the area between the intersections of the orange line with the blue line is the approximate window used when optimizing the pulse shapes.}
  \label{fig:boxcar}
\end{figure}

In Fig.~\ref{fig:boxcar}, we plot four example transient echoes, two produced from different Gaussian observer pulse sequences and two from different swept observer pulse sequences. As is evident from the echoes plotted in blue, their shapes are asymmetrical and not Gaussian. While more echoes could be plotted, any transient echo produced by the Gaussian observer sequence for a given set of parameters roughly resembles the two signals on the left and any transient echo produced by the swept observer sequence for a given set of parameters roughly resembles the two signals on the right. The difference between the two is due to the fact that the swept observer pulse sequence excites a larger bandwidth of spins, meaning a narrower echo in time. In each plot there are two vertical black lines. These lines indicate the lower limit and upper limit of the optimal integration window, which is found by optimizing the $\textit{SNR}$, Eq.~\eqref{eq:integrated_echo}. It should be noted that since these echoes are not symmetrical, the integration window need not be symmetric about zero. The reason for not using this optimal window in the optimization of the pulse shapes is that solving for the optimal integration window for every iteration of the optimization is computationally expensive. We instead integrated until the echo decreases to $\exp \left(-1.4^2/2\right)$ of its peak, the value indicated by the orange line in Fig.~\ref{fig:boxcar}. This approximated window is almost indistinguishable from the optimal window. The difference in the resulting $\textit{SNR}$ value is less than $1\%$ for the Gaussian observer sequence and less than $5\%$ for the swept observer sequence. Using the true optimal windows would only increase the improvement ratio of $\textit{MNR}_\mathrm{s}/\textit{MNR}_\mathrm{G}$ by at most $5\%$.

\clearpage
\twocolumngrid
\bibliography{references}

\end{document}